\documentclass[a4paper, 10pt, twocolumn]{article} 
\usepackage[british]{babel}
\usepackage{microtype}
\usepackage{amsmath,amsfonts,amsthm}
\usepackage[svgnames,table]{xcolor}
\definecolor{GammaDarkGreen}{rgb}{0.113,0.278,0.2745}
\definecolor{GammaCharcoal}{rgb}{0.0706, 0.0706, 0.0706}
\definecolor{GammaRed}{HTML}{B71325}
\definecolor{GammaGreen}{HTML}{004846}
\usepackage{booktabs}
\usepackage{lastpage}
\usepackage{graphicx}
\usepackage{enumitem}
\setlist{leftmargin=*,itemsep=0.4ex,parsep=0ex,topsep=0.8ex,partopsep=0ex}
\setlist[itemize]{label=\color{GammaRed}$\triangleright$}
\usepackage{sectsty}
\chapterfont{\normalfont\Large\color{GammaRed}}
\sectionfont{\normalfont\Large\color{GammaRed}}
\subsectionfont{\normalfont\large\color{GammaCharcoal}}
\subsubsectionfont{\normalfont\normalsize\color{GammaGreen}}

\usepackage{subfig}

\usepackage{caption}
\DeclareCaptionLabelFormat{abbrevfig}{\color{GammaRed}Fig.\ #2}
\DeclareCaptionLabelFormat{abbrevtab}{\color{GammaRed}Tab.\ #2}
\usepackage[pdftex]{hyperref}
\pdftrailerid{}
\hypersetup{colorlinks=true,linkcolor=GammaDarkGreen,citecolor=GammaDarkGreen,filecolor=GammaDarkGreen,urlcolor=GammaDarkGreen}

\addto\extrasenglish{%
}

\usepackage{geometry}
\usepackage[utf8]{inputenc}
\usepackage[T1]{fontenc}
\IfFileExists{nimbusmononarrow.sty}{\usepackage{nimbusmononarrow}}{}
\usepackage{tgheros}
\usepackage{sansmath}
\usepackage{fancyhdr}
\usepackage{titling}

\newcommand{\authorstyle}[1]{{\large\color{GammaCharcoal}#1}}
\newcommand{\institution}[1]{{\footnotesize\itshape\color{GammaDarkGreen}#1\/}}

\pretitle{%
    \noindent
    \begin{minipage}[t]{0.63\textwidth}\vspace{20pt}
        \LARGE\color{GammaRed}
}

\posttitle{%
    \end{minipage}%
    \hfill
    \begin{minipage}[t]{0.33\textwidth}\vspace{-50pt}
        \raggedleft
        \includegraphics[width=\linewidth]{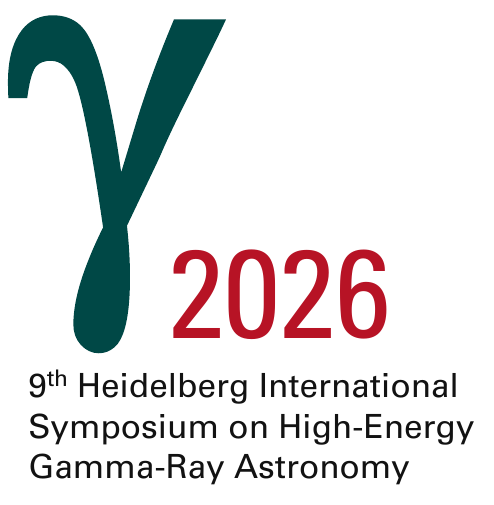}
    \end{minipage}%
}

\preauthor{\color{GammaDarkGreen}}
\postauthor{}
\predate{\begin{flushleft}\large\color{GammaRed}}
\postdate{\par\end{flushleft}}

\usepackage{lettrine}
\usepackage{xstring}
\newcommand{\initial}[1]{\lettrine[lines=2,findent=4pt,nindent=0pt]{\color{GammaRed}\emph{#1}}{}}
\newcommand{\lettrineabstract}[1]{\StrLeft{#1}{1}[\firstletter]\initial{\firstletter}\emph{{\StrGobbleLeft{#1}{1}}}}

\usepackage[sorting=none,style=science,giveninits=true,citestyle=numeric]{biblatex}
\usepackage[autostyle=true]{csquotes}

\usepackage{lipsum}  

\title{
    Physical characterisation of MSH~15-52 through a joint analysis of 3D Fermi-LAT and eROSITA data with Gammapy 
}

\author{
	\authorstyle{K.~Egg\textcolor{GammaDarkGreen}{\textsuperscript{1}}, A. M. W.~Mitchell\textcolor{GammaDarkGreen}{\textsuperscript{1}}, F.~Acero\textcolor{GammaDarkGreen}{\textsuperscript{2,3}}}
	\newline\newline
    {\footnotesize
        \textsuperscript{\color{GammaDarkGreen}1}\institution{Erlangen Centre for Astroparticle Physics (ECAP), Friedrich-Alexander-Universität Erlangen-Nürnberg, Germany.}\\
        \textsuperscript{\color{GammaDarkGreen}2}\institution{FSLAC IRL 2009, CNRS/IAC, La Laguna, Tenerife, Spain.}\\
        \textsuperscript{\color{GammaDarkGreen}3}\institution{AIM, CEA, CNRS, Université Paris-Saclay, Université de Paris, F-91191 Gif-sur-Yvette, France.}
    }\\
}

\date{\today}
\newcommand{\website}{\href{https://plan.events.mpg.de/event/543/}{Proceedings of the 9th Heidelberg Gamma-Ray Symposium}} 

\begin{document}
\sansmath\maketitle
\thispagestyle{fancy}

\lettrineabstract{Several classes of galactic sources, including supernova remnants (SNRs), stellar clusters and pulsar wind nebulae (PWNe), are known to accelerate charged particles to TeV or even PeV energies. While direct observation of these highly energetic particles is not possible, we can reconstruct their properties by probing the non-thermal photon emission they induce in their interactions with local magnetic and radiation fields. This non-thermal emission is emitted across a major part of the electromagnetic spectrum, making multiwavelength (MWL) analyses essential in its study. Joint analyses at event level present a highly desirable approach to this, as they allow the simultaneous fit of e.g. background and absorption models and thus draw a more statistically comprehensive picture of the emission.
\\
We present our work on a thorough physical characterization of the PWN MSH~15-52. With the Gammapy python package for gamma-ray astronomy we perform the first joint analysis of three-dimensional eROSITA X-ray data and Fermi-LAT gamma-ray data and characterize the underlying particle spectrum of the PWN. We use template models to disentangle the thermal and non-thermal X-ray emission. Furthermore we make use of Gammapy's implementation of the nautilus algorithm to map out the complex parameter space of the physical models.}

\section{Introduction}

The H.E.S.S. Galactic plane survey (HGPS) \cite{HGPS_2018} mapped out the Galactic plane in the very-high energy (VHE, $\sim 0.1 - 100 \, \mathrm{TeV}$) gamma-ray range. Classification of the HGPS sources showed that the majority of identified Galactic sources are Pulsar Wind Nebulae (PWNe), sources that are created by outflows of accelerated charged particles around pulsars.
MSH~15-52 is a bright PWN that is prominently visible from VHE gamma-rays down to radio energies. Due to its characteristic shape in X-rays it is also known as the "hand of god". H.E.S.S. detected this PWN in 2005 \cite{HESS_MSH_2005}, and it was also detected by Fermi-LAT \cite{Fermi_MSH_2010}, X-ray instruments, such as XMM-Newton \cite{Schoeck_2010}, and in radio, e.g. by ATCA \cite{Zhang_2025}. Using MWL gamma-ray, X-ray, and radio data, we seek to characterize its properties with physical models, using a wider array of data and new methods compared to \cite{eROSITA_ICRC_2025}.

As was shown, e.g. in \cite{Crab_2024}, the multiwavelength (MWL) spectral energy distribution (SED) of a PWN is crucial in understanding its properties. Where possible, an analysis on photon-level data is preferable to a fit on flux points, that does not permit e.g. variation of background components \cite{Rosillo_2025}. In our analysis we thus aim to employ event-level data to enable a comprehensive characterisation of the source.
\section{Data and Software}

We conduct a MWL fit using v2.1 of the open-source package Gammapy \cite{Gammapy_2_1,Donath_2023}. While Gammapy is optimized for the analysis of gamma-ray data, its flexible format lends itself to a multitude of MWL data, as was e.g. demonstrated by \cite{Nigro_2019}, \cite{Rosillo_2025}, and \cite{Egg_2026}.

To characterize the SED of MSH~15-52 we collect data ranging from the radio regime up to the VHE gamma-ray energies of the H.E.S.S. array. For this purpose we use three-dimensional (RA, Dec, energy) event-level data from the eROSITA telescope \cite{Predehl_2021,Merloni_2024} and Fermi-LAT \cite{Atwood_2009}. VHE gamma-ray H.E.S.S. flux points from \cite{Mohrmann_2019} are added, while the ATCA radio flux is estimated from \cite{Zhang_2025}.

We analyse a deep eROSITA exposure of MSH~15-52 that was released in the course of the eROSITA early data release (EDR)\footnote{\url{https://erosita.mpe.mpg.de/edr/}}. Using the \texttt{eROdata} pipeline presented in \cite{Egg_2026} we convert the events-level data into a Gammapy-compatible DL4 format. A mask is defined to exclude known point sources from the eROSITA DR1 catalog \cite{Merloni_2024} and limit the energy range to $1.5$ to $7 \,$keV. 

\begin{figure}
    \centering

    \includegraphics[width=0.9\linewidth]{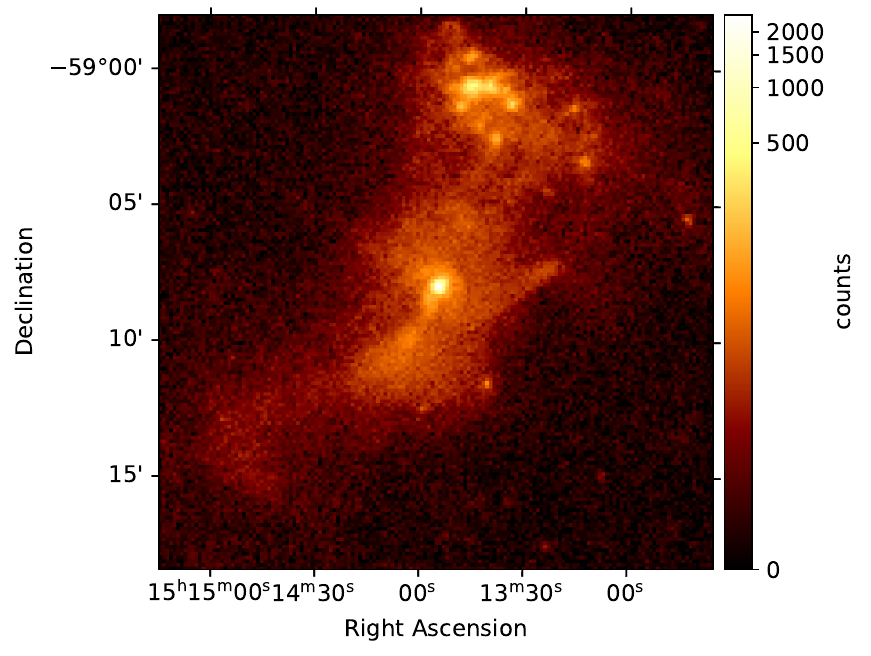}
    \includegraphics[width=0.9\linewidth]{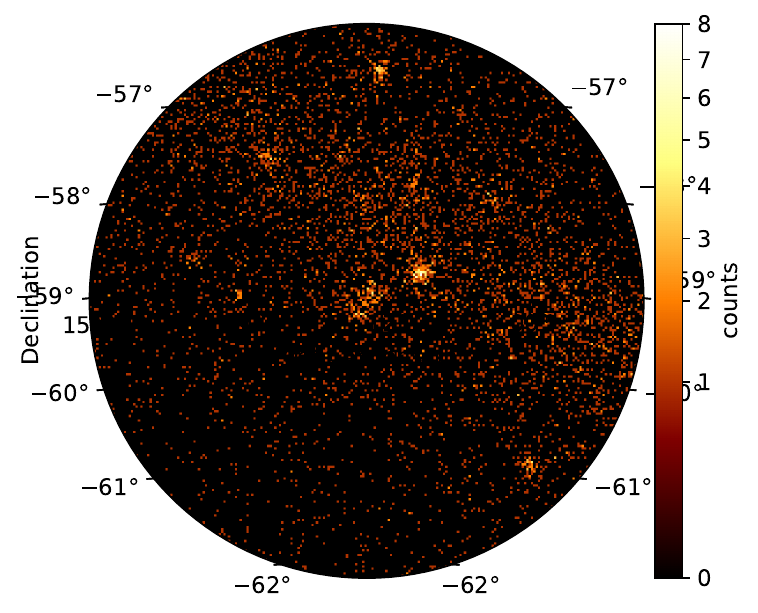}

    \caption{Gammapy DL4 datasets used in the analysis. Top: eROSITA counts map, Bottom: Fermi-LAT counts map (PSF3 only).}
    \label{fig:datasets}
\end{figure}

We use photon-level SOURCE (evclass 128) Fermi-LAT data. The events are split into four point-spread function (PSF) classes (PSF0 to 3) depending on the quality of their directional reconstruction. PSF\,1, 2, and 3 events were used in this analysis. The data are prepared using the Fermipy software \cite{Fermipy_2017} and read into Gammapy using the dedicated framework for Fermi-LAT data.
An overview of the different datasets used is given in Figure \ref{fig:datasets}.

\section{Data analysis}

In this section we explain the process of the MWL analysis and modelling. 

\subsection{Model definitions}
\label{sec:models}
\subsubsection{MSH~15-52}

We model the MWL SED of MSH~15-52 using the naima package \cite{naima_2015}. We assume a leptonic one-zone scenario with an underlying particle spectrum that follows an exponential-cutoff power-law, i.e.
\begin{equation}
    N(E) = A \left(\frac{E}{1\,\mathrm{TeV}}\right) ^ {-\alpha} \exp \left(- \left(\frac{E}{E_{cutoff}}\right)^{1/2} \right),
\end{equation}
where $N(E)$ is the number of particles for an energy $E$, $A$ is the amplitude, $\alpha$ the index, and $E_\mathrm{cutoff}$ the cutoff energy of the exponential-cutoff power-law. The particle spectrum additionally possesses the minimum and maximum energy $E_\mathrm{e, min}$ and $E_\mathrm{e, max}$ respectively.
The Synchrotron and Inverse Compton radiation resulting from this particle population is calculated. The radiation fields at the source position are estimated from \cite{Popescu_2017}. Photoelectric absorption which affects soft X-ray energy photons is added to the model description via the $\mathrm{TBabs}$ model \cite{Wilms_2000}.

The full spectral flux $\phi_\mathrm{total}$ for MSH~15-52 is therefore
\begin{equation}
    \phi_\mathrm{total} (E, \hat{\theta}) = \mathrm{TBabs}(N_H, E) \cdot (\phi_\mathrm{Syn}(E, B, \hat{\theta}) + \phi_\mathrm{IC}(E, \hat{\theta})  ),
\end{equation}
where $\phi_\mathrm{Syn}$ is the synchrotron flux and $\phi_\mathrm{IC}$ is the inverse Compton flux. $\mathrm{TBabs}$ denotes the absorption component. $B$ describes the magnetic field strength, while $\hat{\theta}$ encapsulates all other spectral modelling parameters.

To describe the different morphologies of the PWN in the X-ray and gamma-ray regime, separate spatial models are defined for the eROSITA and Fermi-LAT datasets. Using Principal Component Analysis (PCA), we construct a spatial template model from the eROSITA counts map. This technique allows us to separate the non-thermal component in the counts data to obtain a good spatial description of the emission.

For the Fermi-LAT data a \texttt{GeneralizedGaussianSpatialModel} is used, which is defined as
\begin{align}
    \phi(\text{lon}, \text{lat})  = \phi(\text{r}) = N \times \exp \left[ - \left( \frac{r}{r_{\rm eff}} \right)^ {\left( 1/\eta \right)} \right] \, \\
    \text{with } N = \frac{1}{ 2 \pi \sqrt(1-e^2) r_{0}^2 \eta \Gamma(2\eta)}\,\\
    \text{and } r_{eff}(\text{lon}, \text{lat}) = \sqrt{
    (r_M \sin(\Delta \phi))^2 +
    (r_m \cos(\Delta \phi))^2
}.
\end{align}

\subsubsection{Other models}
For a complete description of the emission in and around the source region, a number of other models are defined and fit in addition to MSH~15-52.

Due to the rather large Fermi-LAT PSF, the 4FGL \cite{fermi_4fgl} best fit models of all other sources in the vicinity are included in the fit. All of their parameters are frozen, except for the normalization of the close and bright pulsar PSR\,J1509-5850, which is left free.
The IEM and isotropic Fermi background models are included in the fit as well. Furthermore margins of $2\, \mathrm{deg}$ are masked out at the edges of the dataset to limit PSF-induced noise from outside the dataset region.

In the soft X-ray regime MSH~15-52 overlaps with the thermal remnant RCW89. We model this thermal emission with a separate PCA-generated spatial template model. As a spectral model we use the  description of \cite{Yatsu_2005}, who fitted a thermal \texttt{vnei} model to an RCW89 spectrum.
The eROSITA background is furthermore modelled using the description by \cite{Ponti_et_al_2023}, including the filter-wheel-closed (FWC) model by \cite{Yeung_2023} that described the instrumental and particle background. The definition of two separate model components is hereby necessary due to fact that the FWC model is not folded with the exposure IRF. The model parameters are fit on a 1D background spectrum extracted from eROSITA DR1 data and frozen. The normalizations of both background components are left as free model parameters.

\subsection{Bayesian Sampling using nautilus}
The model description of MSH~15-52 that is defined in Section \ref{sec:models} leaves us with sixteen free parameters, which is difficult, if not impossible for Gammapy's standard fitting procedure to minimize. We thus employ the Bayesian nested sampling algorithm implemented in the nautilus package \cite{Lange_2023} to find the global minimum of our model description. For the nested sampling procedure priors need to be set on every free parameter. Live points are then spread evenly over the generated parameter space. By removing live points with bad likelihoods and generating new points to replace them, the global minimum of the likelihood surface can thus be found.

While Gammapy v2.1 supports nested sampling, the nautilus backend was only implemented for v2.2 and thus included manually for this analysis.

\section{Results and Discussion}

\begin{table}
    \centering
    \begin{tabular}{|c|c|c|c|}
        \hline
        \rowcolor{lightgray}
        {\textbf{Name}} & {\textbf{Value}} & {\textbf{Error}} & {\textbf{Unit}} \\
        \hline \hline
        $N_H$ & $1.65$ & $0.08$  & $10^{22}\,\mathrm{cm}^{-2}$ \\
        \hline
        $A$ & $5.7\mathrm{e}35$ & $3\mathrm{e}34$ & $1/\mathrm{eV}$\\
        \hline
        $\alpha$ & $2.58$ & $0.05$ & \\
        \hline
        $E_\mathrm{cutoff}$ & $20$ & $6$ & TeV \\
        \hline
        $E_{\mathrm{e, min}}$ & $60$ & $20$ &  GeV \\
        \hline
        $B$ & $10.9$ & $0.6$ & $\mu$G \\
        \hline
    \end{tabular}
    \caption{MSH~15-52 best fit parameters from nautilus sampling.}
    \label{tab:sampling_results}
\end{table}

\begin{figure*}
    \centering
    \includegraphics[width=0.8\linewidth]{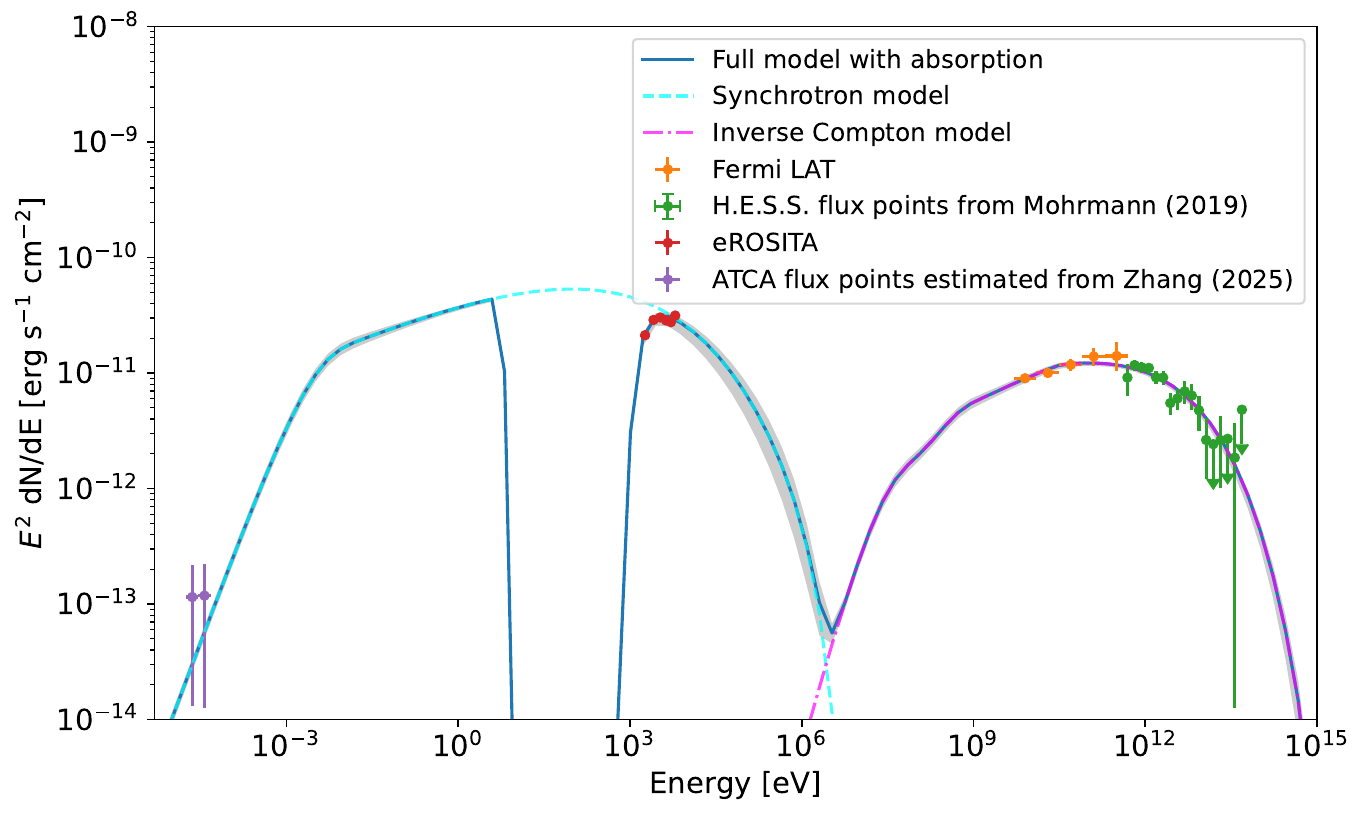}
    \caption{SED plot showing the best fit naima model for MSH~15-52. The eROSITA and Fermi-LAT flux points were derived from the best fit model. The ATCA flux point were estimated from \cite{Zhang_2025}; the H.E.S.S. flux points were taken from \cite{Mohrmann_2019}.}
    \label{fig:sed_plot}
\end{figure*}
\begin{figure*}
    \centering
    \includegraphics[width=\linewidth]{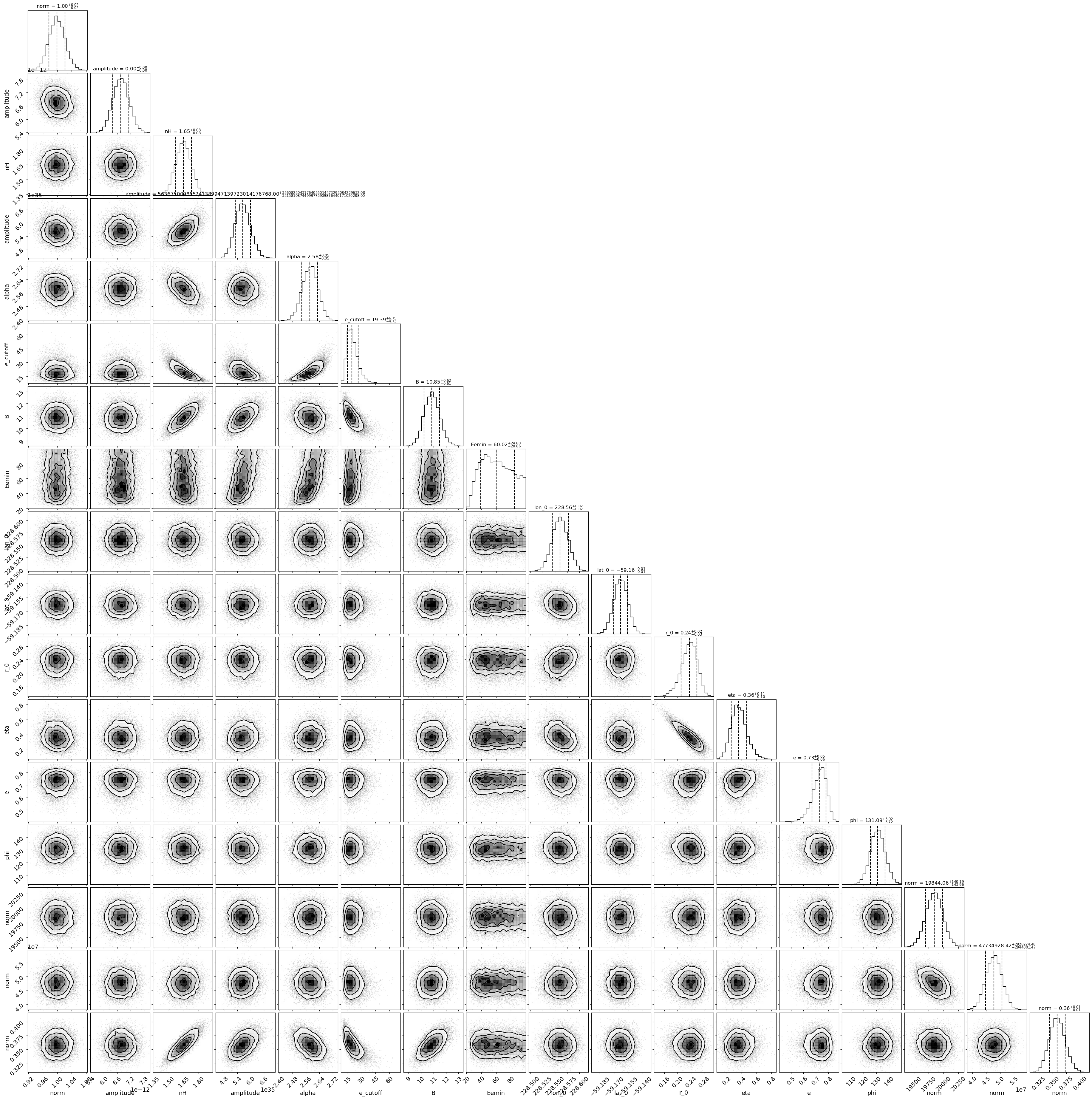}
    \caption{Corner plot showing the results of the Bayesian nested sampling using nautilus for all free parameters in the fit.}
    \label{fig:corner_plot}
\end{figure*}

A global minimum is found through the nested sampling with nautilus, as can be seen in the associated corner plot in Figure \ref{fig:corner_plot}, that shows the distribution and correlations of the parameter samples. The best fit SED can be seen in Figure \ref{fig:sed_plot}. The eROSITA and Fermi-LAT flux points in Figure \ref{fig:sed_plot} were extracted from the best fit model. The data are clearly well described by the fit.
The average parameter values from the sampling can be found in Table \ref{tab:sampling_results}, the error is defined as the standard distribution among the samples.

We find an index of $2.58 \pm 0.05$ for the particle spectrum, with a cut-off at $20 \pm 6 \, \mathrm{TeV}$.
The magnetic field strength in the region is found to be $10.9 \pm 0.6 \, \mu \mathrm{G}$. These results paint the picture of a young and active PWN. Differences in these values to the results found in \cite{eROSITA_ICRC_2025} can be explained by the improved model description with template models, as well as a better approximation of the IC radiation field.

It should be noted, of course, that some approximations are made in this model description. In spite of the different spatial morphology at X-ray and gamma-ray energies, we assume a one-zone model. As a result we are most likely underestimating the magnetic field strength of the PWN, which is assumed to be uniform--another simplification. 
Furthermore a uniform spectral model over each spatial component is assumed, which is not completely accurate for MSH~15-52 or RCW89, for which changes in e.g. index over the source morphology have been reported (see \cite{Dang_2026,Schoeck_2010,Yatsu_2005}).
Additionally the template models help us resolve the complex X-ray morphology of MSH~15-52 but their shape is not free to change, which may limit the flexibility of our description.

The simplifications made to the model description do, however, serve the important goal of enabling the 3D joint event-level fit on all datasets simultaneously, which opens up new pathways for the analysis of non-thermal emission. By analysing 3D eROSITA data instead of 1D spectra, we are able to make use of the spatial dimensions of the data cube to separate the emission from point sources and the overlapping RCW89. Including hydrogen absorption into our model description limits systematics resulting from the extraction of "unabsorbed" flux points.
The same applies to a number of other nuisance parameters, such as background normalizations. Leaving these parameters free to vary increases the chance of finding the true minimum of our model description and obtaining realistic parameter estimates.

\section{Conclusion}

In this work we have conducted an MWL analysis of the PWN MSH~15-52 using eROSITA and Fermi-LAT 3D event-level data and ATCA and H.E.S.S. flux points. We model the PWN under a one-zone assumption, using physical naima models and separate spatial models to describe the different morphologies of the PWN in X-rays and gamma-rays. To find the global minimum of our model we employ Bayesian nested sampling with the nautilus package.

We present the datasets, model components, and the results of the sampling. In our one-zone framework we can constrain the magnetic field strength at $B=10.9 \pm 0.6 \, \mathrm{\mu G}$ and the particle spectrum cut-off energy at $E_{\mathrm{cutoff}} = 20 \pm 6\, \mathrm{TeV}$.

This analysis furthermore serves as a proof-of-concept for the great prospects of 3D MWL modelling in Gammapy.

\section*{Acknowledgments}
{\footnotesize
We thank Giovanni Cozzolongo for his help in preparing the Fermi-LAT data.\\
K. Egg and A. M. W. Mitchell are supported by the Deutsche Forschungsgemeinschaft, DFG project number 452934793.\\
This work made use of Gammapy \cite{Donath_2023}, a community-developed Python package. The Gammapy team acknowledges all Gammapy past and current contributors, as well as all contributors of the main Gammapy dependency libraries: \href{https://numpy.org/}{NumPy}, \href{https://scipy.org}{SciPy}, \href{http://www.astropy.org}{Astropy}, \href{https://astropy-regions.readthedocs.io}{Astropy Regions}, \href{https://scikit-hep.org/iminuit}{iminuit}, \href{https://matplotlib.org}{Matplotlib}.\\
This work is based on data from eROSITA, the soft X-ray
instrument aboard SRG, a joint Russian-German science
mission supported by the Russian Space Agency (Roskosmos), in the interests of the Russian Academy of Sciences
represented by its Space Research Institute (IKI), and the Deutsches Zentrum für Luft- und Raumfahrt (DLR). The
SRG spacecraft was built by Lavochkin Association (NPOL) and its subcontractors, and is operated by NPOL with
support from the Max Planck Institute for Extraterrestrial Physics (MPE). The development and construction of the
eROSITA X-ray instrument was led by MPE, with contributions from the Dr. Karl Remeis Observatory Bamberg \&
ECAP (FAU Erlangen-Nuernberg), the University of Hamburg Observatory, the Leibniz Institute for Astrophysics
Potsdam (AIP), and the Institute for Astronomy and Astrophysics of the University of Tübingen, with the support of
DLR and the Max Planck Society. The Argelander Institute for Astronomy of the University of Bonn and the Ludwig
Maximilians Universität Munich also participated in the science preparation for eROSITA.\\
The eROSITA data shown here were processed using the eSASS software system developed by the German
eROSITA consortium.\\
}

\newcommand*\aap{A\&A}
\let\astap=\aap
\newcommand*\aapr{A\&A~Rev.}
\newcommand*\aaps{A\&AS}
\newcommand*\actaa{Acta Astron.}
\newcommand*\aj{AJ}
\newcommand*\ao{Appl.~Opt.}
\let\applopt\ao
\newcommand*\apj{ApJ}
\newcommand*\apjl{ApJ}
\let\apjlett\apjl
\newcommand*\apjs{ApJS}
\let\apjsupp\apjs
\newcommand*\aplett{Astrophys.~Lett.}
\newcommand*\apspr{Astrophys.~Space~Phys.~Res.}
\newcommand*\apss{Ap\&SS}
\newcommand*\araa{ARA\&A}
\newcommand*\azh{AZh}
\newcommand*\baas{BAAS}
\newcommand*\bac{Bull. astr. Inst. Czechosl.}
\newcommand*\bain{Bull.~Astron.~Inst.~Netherlands}
\newcommand*\caa{Chinese Astron. Astrophys.}
\newcommand*\cjaa{Chinese J. Astron. Astrophys.}
\newcommand*\fcp{Fund.~Cosmic~Phys.}
\newcommand*\gca{Geochim.~Cosmochim.~Acta}
\newcommand*\grl{Geophys.~Res.~Lett.}
\newcommand*\iaucirc{IAU~Circ.}
\newcommand*\icarus{Icarus}
\newcommand*\jcap{J. Cosmology Astropart. Phys.}
\newcommand*\jcp{J.~Chem.~Phys.}
\newcommand*\jgr{J.~Geophys.~Res.}
\newcommand*\jqsrt{J.~Quant.~Spectr.~Rad.~Transf.}
\newcommand*\jrasc{JRASC}
\newcommand*\memras{MmRAS}
\newcommand*\memsai{Mem.~Soc.~Astron.~Italiana}
\newcommand*\mnras{MNRAS}
\newcommand*\na{New A}
\newcommand*\nar{New A Rev.}
\newcommand*\nat{Nature}
\newcommand*\nphysa{Nucl.~Phys.~A}
\newcommand*\pasa{PASA}
\newcommand*\pasj{PASJ}
\newcommand*\pasp{PASP}
\newcommand*\physrep{Phys.~Rep.}
\newcommand*\physscr{Phys.~Scr}
\newcommand*\planss{Planet.~Space~Sci.}
\newcommand*\pra{Phys.~Rev.~A}
\newcommand*\prb{Phys.~Rev.~B}
\newcommand*\prc{Phys.~Rev.~C}
\newcommand*\prd{Phys.~Rev.~D}
\newcommand*\pre{Phys.~Rev.~E}
\newcommand*\prl{Phys.~Rev.~Lett.}
\newcommand*\procspie{Proc.~SPIE}
\newcommand*\qjras{QJRAS}
\newcommand*\rmxaa{Rev. Mexicana Astron. Astrofis.}
\newcommand*\skytel{S\&T}
\newcommand*\solphys{Sol.~Phys.}
\newcommand*\sovast{Soviet~Ast.}
\newcommand*\ssr{Space~Sci.~Rev.}
\newcommand*\zap{ZAp}
\renewcommand*{\bibfont}{\footnotesize}

\printbibliography[title={References}]

\end{document}